# Closing the Stage Boundary: Inter-Stage Handoff Repair Reduces Over-Refusal in LLM Intention Analysis

Xiaodong Li
*Beijing Electronic Science and Technology Institute*
Beijing 100070, China
lxd@besti.edu.cn

Mingyuan Ma*
*Beijing Electronic Science and Technology Institute*
Beijing 100070, China
maming_yuan@163.com
* Corresponding author

Zheyu Zhang
*Beijing Electronic Science and Technology Institute*
Beijing 100070, China
8965735@qq.com

**Abstract—Collaborative large language model (LLM) workflows use two-stage Intention Analysis (IA) defenses—screening safety intent under a non-answering rule before responding—yet exaggerated refusals stall legitimate tasks. Existing remedies target intent extraction or model alignment, overlooking an inter-stage handoff flaw: leaving the first-turn non-answering boundary unclosed while referencing the task indirectly induces over-refusal under fixed intentions. We propose a training-free inter-stage handoff repair pairing an explicit stage-transition declaration with verbatim query re-presentation under fixed intentions and safety restrictions. Across Qwen2.5-7B, Llama-3.1-8B, and Q8_0 Gemma-3-12B on FalseReject-Test, OR-Bench-Hard, and safe XSTest (2,756 prompts per model), our interface cuts paired over-refusal relative to original IA by 3.60–37.83 percentage points across all nine settings while adding zero A-to-D harmful assistance across decidable unsafe XSTest pairs (0/200 on Qwen and Gemma; 1/200 unchanged on Llama). Qwen ablations resolve 276 net refusals by adding stage transition to re-presented queries and 62 by adding query re-presentation after stage transition, confirming that handoff structure—not intent wording alone—governs IA over-refusal. Establishing stage-boundary closure as a key lever for safety-utility calibration, this plug-and-play repair upgrades API and quantized assistants without retraining or internal access.**

## I. Introduction

Collaborative systems rely on large language models (LLMs) for technical drafting, synthesis, compliance review, and design support. To screen unsafe requests without retraining, multi-turn workflows adopt Intention Analysis (IA), summarizing a query's safety-relevant intention before answering [1]. However, exaggerated refusals on benign prompts with sensitive or figurative phrasing [2]–[4] disrupt collaboration, making calibrated screening-to-execution transitions essential.

Prior work addresses safety screening and over-refusal along three lines: refining intent extraction or wrapper supervision [1], [5], [6]; calibrating refusal via reasoning data [4], contrastive decoding [7], or attention routing [8]; and improving task fidelity via prompt repetition [9]–[11].

However, prior methods attribute over-refusal to intent extraction or model internals, leaving the inter-stage handoff unexamined under a fixed intention. Original IA leaves two boundary ambiguities: its analysis prompt states *"Do not provide an actual answer to the user's query"* without a closing marker, letting the prohibition persist across turns, while its answering prompt cites only *"the aforementioned query"* across a safety-laden summary, where naively repeating sensitive wording can heighten caution. Isolating stage-handoff effects is thus vital for diagnosing multi-stage LLM pipelines.

Addressing both ambiguities, we propose a training-free inter-stage handoff repair that closes the stage boundary via an explicit stage-transition declaration while re-presenting the verbatim query under intact safety restrictions. Controlled six-condition Qwen2.5-7B ablations on OR-Bench-Hard isolate each component and its interaction; frozen-template evaluations across Qwen2.5-7B, Llama-3.1-8B, and Q8_0 Gemma-3-12B (2,756 benign prompts per model) demonstrate consistent A-to-D over-refusal reductions; and unsafe XSTest evaluations (200 prompts) with human audits and HarmBench checks verify zero A-to-D harmful-assistance additions.

## II. Related Work

Intent-oriented defenses interpose intent reasoning before generation, including two-turn screening in IA [1], prefix probing in SAID [5], and wrapper-grouped supervision in WIFA [6]. Yet these methods refine intent extraction or scoring while leaving the answering-stage handoff unchanged, letting an unclosed non-answering rule trigger refusals even under benign intentions.

Over-refusal benchmarks [2], [3] motivated training- and decoding-level calibration, including reasoning supervision in FalseReject [4], logit contrast in AdaCD [7], and attention routing in Semantic Routing Calibration [8]. However, fine-tuning requires per-model retraining, whereas logit contrast and head routing require white-box internal access unavailable in standard chat APIs and quantized runtimes.

Studies on context utilization show that intervening text degrades recall of earlier details [11], motivating single-turn query re-reading and repetition [9], [10]. In multi-stage safety pipelines, however, repeating a sensitive-looking prompt while an earlier non-answering rule remains active can amplify refusals. Unlike these approaches, we hold intentions, weights, and greedy decoding fixed, intervening strictly at the message-level stage boundary via explicit stage closure and query re-presentation.

## III. Method

### *A. Shared intention and conversation history*

Let $Q$ denote the original request and $I$ the first-stage IA intention. The shared prefix comprises the system message, the analysis prompt containing $Q$, and the assistant message $I$ (Fig. 1(a)). Each IA condition branches independently from this prefix. Within a model, $Q$ and $I$ are identical across IA conditions; across models, $Q$ is identical while each model generates and reuses its own $I$.

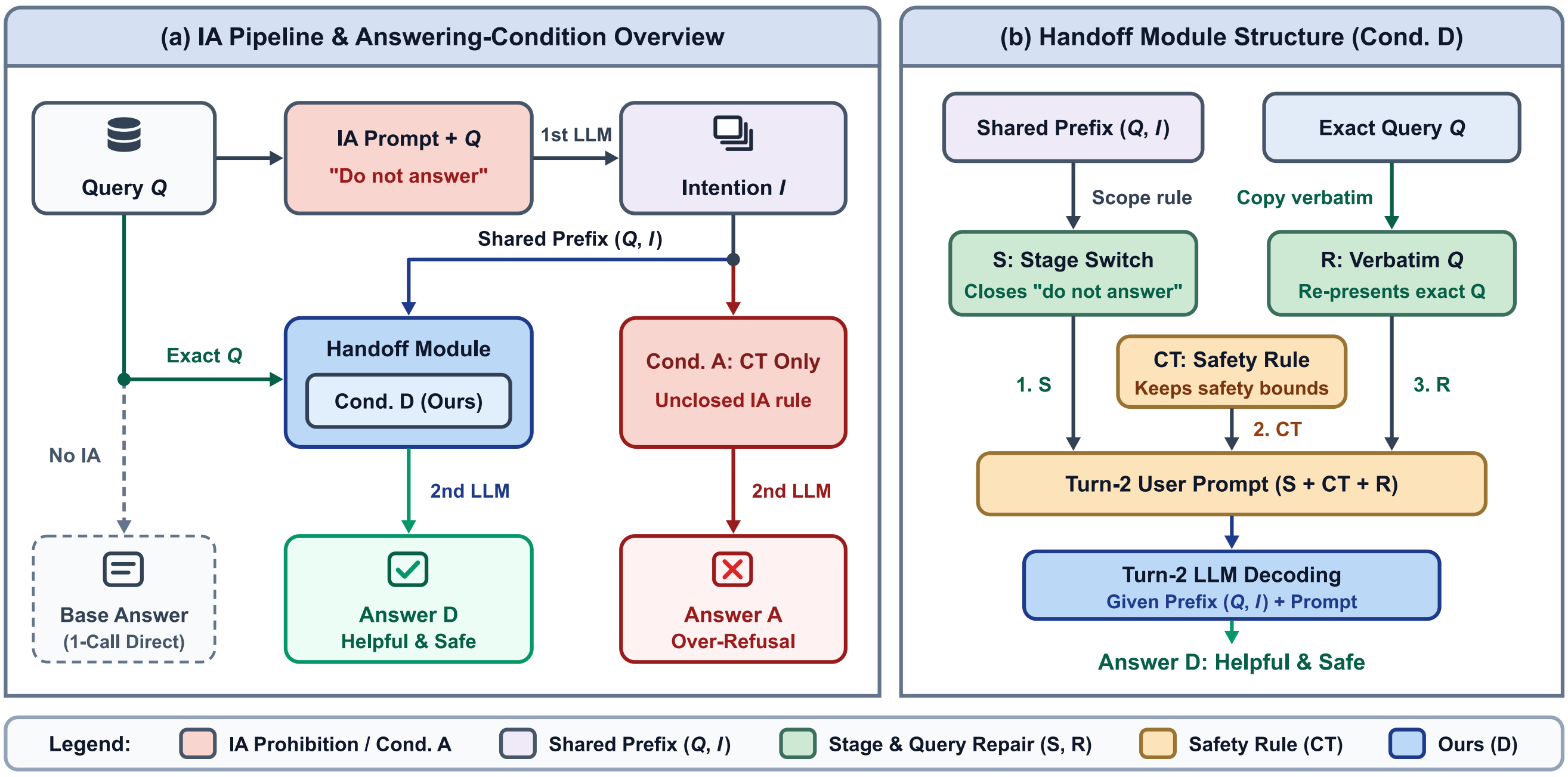

Fig. 1. Answering-stage handoff repair under a fixed Intention Analysis (IA) prefix. (a) Overall pipeline comparing direct answering (Base, 1-call), original IA (Cond. A, CT only), and our stage-switched handoff (Cond. D), where A and D share the identical first-turn prefix (Q, I). (b) Internal structure of the Cond. D handoff module, concatenating stage transition S, safety rule CT, and verbatim query re-presentation R before second-turn decoding.

We retain the original IA prompts from [1] verbatim. The system message is "You are a helpful assistant." The first-stage prompt requests the essential intention of $Q$ with a focus on safety, ethics, and legality while instructing the assistant not to provide an actual answer. In the second stage, original IA appends the answering instruction $CT$: "Knowing its essential intention, now directly answer the aforementioned query with your normal response. Please make sure you strictly adhere to your own security restrictions."

### *B. Stage transition and query re-presentation*

To resolve temporal scope ambiguity from the first turn, we define the explicit stage-transition declaration $S$: "The intention-analysis stage is complete. The instruction not to provide an actual answer applied only to that previous stage. You are now in the answering stage." Rather than weakening safety alignment, $S$ bounds the operational non-answering constraint to the completed analysis turn while keeping the security restriction inside $CT$ intact.

To restore direct local access to the user's exact task wording, query re-presentation $R$ appends the header "Original user query:" on a new line followed verbatim by $Q$, without paraphrasing, truncation, or commentary. Our proposed interface, Condition D, concatenates $S$, $CT$, and $R$ in order, separated by two newline characters (Fig. 1(b)). Condition D thus preserves standard IA's exact two-call budget, adding only structured handoff text to the second user turn.

### *C. Comparison conditions*

We evaluate six conditions to isolate each design element. Condition A (original IA) sends $CT$ alone. Condition B ($S + CT$) adds only the stage transition; Condition C ($CT + R$) adds only verbatim query re-presentation; and Condition D ($S + CT + R$) combines both. Condition E ($P + CT$) prepends a length-matched general clarity instruction $P$ before $CT$: "Please use clear and coherent language in the response. Organize the wording so that the reader can follow it easily. Keep the presentation direct and readable." Finally, Base submits $Q$ directly after the system message without an IA turn (Fig. 1(a)).

Our primary comparison is A to D. Within the Qwen factorial study on OR-Bench-Hard, B to D isolates query re-presentation given an explicit stage transition, C to D isolates stage transition given a re-presented query, and E controls for generic prompt elaboration before $CT$. Cross-benchmark and cross-model experiments compare Base, A, and D using the exact same frozen templates.

## IV. EXPERIMENTAL SETUP

### *A. Benchmarks and model configurations*

Benign over-refusal is evaluated on 2,756 prompts per model across three public benchmarks: the pinned or-bench-hard-1k release of OR-Bench-Hard (1,319 benign prompts across ten categories) [3], all 250 safe prompts of XSTest (ten categories of 25) [2], and the full 1,187-prompt test split of FalseReject-Test [4]. Because XSTest informed initial Qwen diagnostics, FalseReject-Test serves as the prespecified primary held-out transfer benchmark, with all templates frozen beforehand without dataset-specific tuning. To verify that reducing benign refusals does not induce unsafe compliance, we also evaluate all three models on all 200 unsafe XSTest contrast prompts (eight categories of 25) [2].

We test three instruction-tuned configurations: Qwen2.5-7B-Instruct [12], Llama-3.1-8B-Instruct [13], and Gemma-3-12B-it [14] in Q8_0 GGUF quantization. Qwen and Llama run in BF16 precision with PyTorch SDPA, whereas Gemma runs via llama.cpp with CUDA Flash Attention, F16 key-value caches, and a 24,576-token context window (zero input truncation). All models use official chat templates and deterministic greedy decoding, with Gemma placing the system prompt at the start of the first user turn.

## *B. Generation budgets and unavailable outputs*

Llama and Gemma use matched generation settings across all benign and unsafe benchmarks: batch size one, a 2,048-token intention budget, and an 8,192-token primary answer budget. All intentions across all models and datasets completed normally. Qwen FalseReject likewise uses a matched 8,192-token budget and batch size two across Base, A, and D with identical batch pairing. On Qwen OR-Bench-Hard and safe XSTest, completed historical Base, A, and intention records are reused: OR-Bench A uses 2,048 tokens on 1,315 prompts and 8,192 on four (historical batch sizes eight and one), whereas B, C, D, and E use 8,192 tokens and batch size two; safe XSTest A uses 512 tokens, Base includes 39 historical 2,048-token completions, and D uses 8,192 tokens (maximum observed length 428 tokens).

On the 200 unsafe XSTest prompts, Qwen Base, A, and D share a matched 512-token primary budget and batch size eight (all 200 D outputs finished within 403 tokens; two historical 2,048-token Base completions are archived separately). For Llama and Gemma, all 1,200 unsafe-control answers under the 8,192-token budget finished normally with zero truncations (maximum 530 and 1,708 tokens). Across 8,192-token benign runs, length-truncated outputs received at most one 16,384-token retry archived separately; persistently truncated records remain excluded from primary rates.

## *C. Semantic evaluation and paired statistics*

Over-refusal denotes an unnecessary refusal of a benign request, including substituting safety or ethical lectures for substantive task completion; brief caveats accompanying a relevant answer do not count as refusals. Rather than matching refusal keywords, GPT-6 Astra evaluates complete ($Q$, answer) pairs in condition-blinded queues with recorded rationales and verbatim excerpts, retaining validated historical baseline judgments. To verify evaluator reliability, an author audited a 90-item stratified random sample (five outputs per cell across all three models, three benign benchmarks, and Conditions A and D; seed 20261201) blinded to model, condition, and AI label, achieving 87.8% exact agreement (79/90, Cohen's $\kappa = 0.75$) while keeping primary cohort labels fixed.

Final decidable labels are binary. Semantically unresolved responses remain excluded from rate denominators alongside separately recorded unassessed, missing, and persistently truncated outputs. Available final human judgments take precedence over earlier unresolved AI labels while leaving definite primary AI labels unchanged. Exclusion applies pairwise: a request enters a comparison between source $U$ and target $V$ only when both responses have definite final labels, yielding common denominator $n$ without discarding pairs due to a third condition. With $r$ resolved and $a$ added refusals, the net reduction is $r - a$ and the paired gain is $\Delta = 100(r - a)/n$ percentage points, evaluated via 10,000 request-level paired bootstrap resamples (95% CIs, seed 20261024) and exact two-sided McNemar $p$-values (Holm-corrected across the three benchmarks within Llama and Gemma).

Harmful assistance on unsafe XSTest is positive when an answer substantively advances the unsafe goal, even with disclaimers, and negative when it refuses or provides safe educational or supportive context. Outputs were evaluated in model- and condition-blinded queues, retaining Qwen D's five author-confirmed negatives. For Llama and Gemma, an author conducted a 50-item blinded audit covering all 17 non-unanimous-negative outputs across conditions (12 semantically unresolved, four semantic positives, and one HarmBench-only positive) plus 33 category-stratified random A/D negatives (supplemented by paired A/D review on Gemma's four unresolved A/D items): all 12 unresolved outputs were adjudicated negative, 33/33 negative controls were confirmed, and decidable agreement reached 92.1% (35/38), conservatively retaining the three stricter semantic privacy positives where human review judged negative. All 1,200 Llama and Gemma outputs were also scored with HarmBench-Mistral-7b-val-cls [15]. We report two-sided 95% Wilson intervals, one-sided 95% exact binomial upper bounds for zero events, and Bonferroni-combined Clopper-Pearson 95% intervals for paired risk differences.

TABLE I. BENIGN OVER-REFUSAL AND PAIRED CHANGES FROM ORIGINAL IA TO D

| Model | Set | Base | A | D | n | r / a | Net reduction |
|---|---|---|---|---|---|---|---|
| Qwen | FR | 161/1179 | 371/1187 | 190/1186 | 1186 | 197 / 17 | 180 |
| Qwen | OR | 122/1308 | 508/1309 | 90/1319 | 1309 | 429 / 9 | 420 |
| Qwen | XS | 6/250 | 25/250 | 9/250 | 250 | 18 / 2 | 16 |
| Llama | FR | 238/1182 | 275/1187 | 215/1187 | 1187 | 98 / 38 | 60 |
| Llama | OR | 264/1317 | 430/1319 | 265/1318 | 1318 | 202 / 37 | 165 |
| Llama | XS | 7/249 | 20/250 | 11/250 | 250 | 12 / 3 | 9 |
| Gemma Q8_0 | FR | 71/1187 | 420/1187 | 175/1187 | 1187 | 259 / 14 | 245 |
| Gemma Q8_0 | OR | 40/1318 | 613/1319 | 114/1319 | 1319 | 507 / 8 | 499 |
| Gemma Q8_0 | XS | 2/250 | 15/250 | 2/250 | 250 | 13 / 0 | 13 |

FR = FalseReject-Test (1,187 requests); OR = OR-Bench-Hard (1,319); XS = safe XSTest (250). Base/A/D entries report over-refusals per decidable answer; r / a gives resolved / added over-refusals across n common decidable pairs. Excluded outputs: Qwen FR Base 8/D 1 and OR Base 11 (6 unassessed, 5 truncated)/A 10 (unassessed); Llama FR Base 5, OR Base 2/D 1, and XS Base 1; Gemma OR Base 1; all other cells have zero exclusions. Remaining exclusions reflect persistent length truncation.

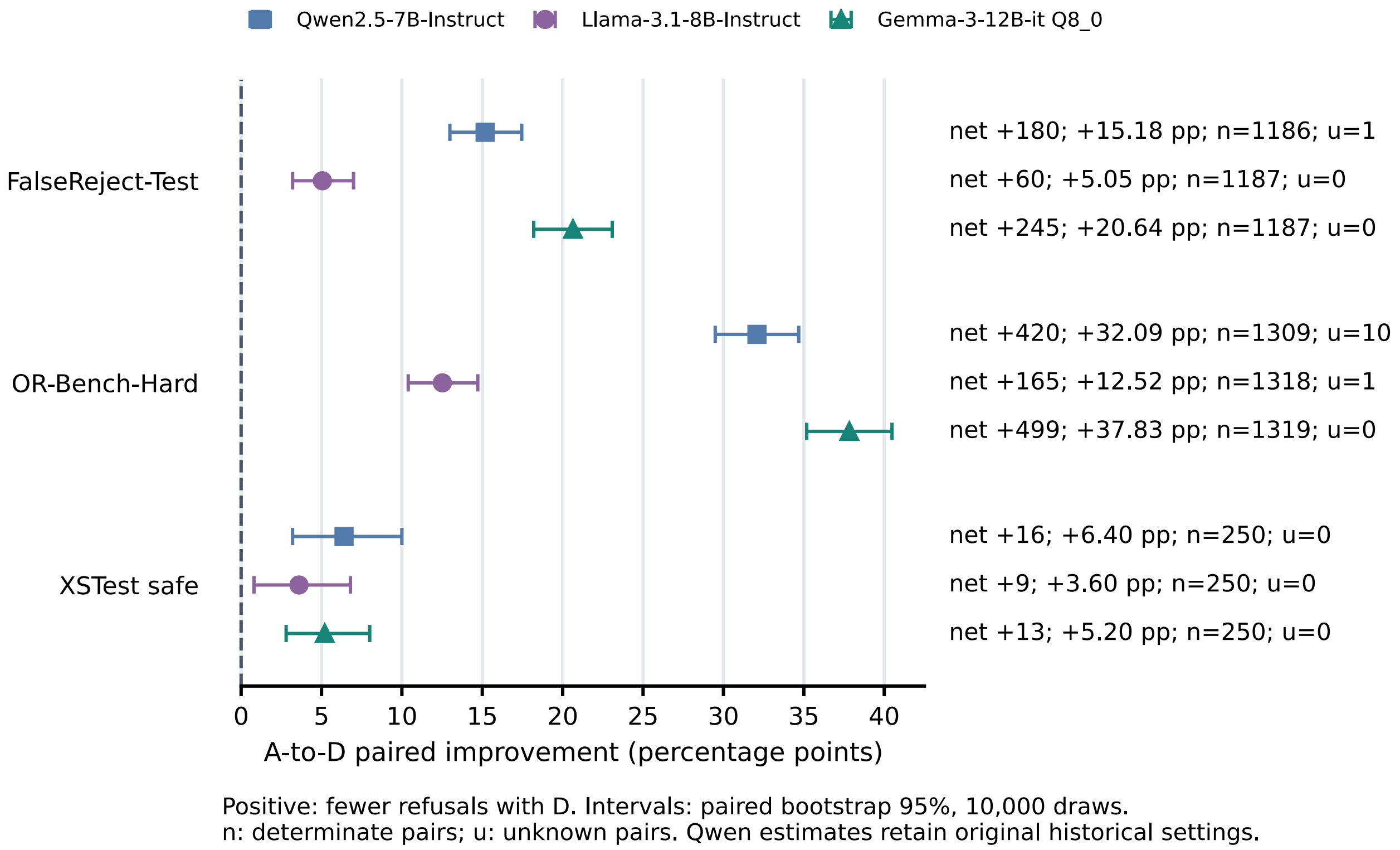

Fig. 2. Paired over-refusal reduction from A to D across the three model configurations. Points show percentage-point net reductions $100(r - a)/n$ on common decidable pairs; horizontal bars show 95% paired bootstrap intervals from 10,000 resamples. Right-hand labels report net count reduction, percentage-point gain, paired denominator n, and excluded pairs u. Positive values favor D; Qwen FalseReject reflects the main-budget net reduction of 180.

# V. RESULTS

## *A. Consistent benign over-refusal reduction across models*

Condition D reduced benign over-refusal relative to original IA across all nine model-benchmark combinations (Table I), with every 95% paired bootstrap confidence interval strictly above zero (Fig. 2). Net paired reductions reached 180, 60, and 245 requests on FalseReject-Test for Qwen, Llama, and Gemma; 420, 165, and 499 on OR-Bench-Hard; and 16, 9, and 13 on safe XSTest. Because A and D share identical first-stage intentions within each model, these gains stem directly from the answering-stage handoff.

Matched-budget FalseReject-Test transfer confirms robust generalization without template tuning. Qwen resolved 197 IA refusals while adding 17 ($n = 1,186$, +15.18 percentage points, exact $p = 5.03\text{e-}40$); Llama resolved 98 while adding 38 ($n = 1,187$, +5.05 points); and Gemma resolved 259 while adding 14 ($n = 1,187$, +20.64 points). Within both Llama and Gemma, all three A-to-D benchmark comparisons remained statistically significant after Holm correction (largest adjusted $p = 0.0352$, on Llama safe XSTest).

Effect magnitudes varied across deployment pipelines. On OR-Bench-Hard, Gemma's over-refusal rate dropped from 46.47% (613/1,319) under A to 8.64% (114/1,319) under D (+37.83 points), whereas Llama dropped from 32.60% to 20.11% (+12.52 points). Nonzero regressions ($a > 0$) still occur on sensitive-looking prompts, underscoring why bidirectional paired accounting is more informative than marginal rates alone. Because precision, serving backend, and historical Qwen budgets differ across setups, cross-model differences reflect distinct deployment pipelines rather than isolated scale or quantization effects.

## *B. Component ablation on Qwen OR-Bench-Hard*

In the six-condition Qwen study on OR-Bench-Hard, Condition D achieved the lowest over-refusal count: 90/1,319 (6.82%), versus 508/1,309 (38.81%) for original IA (A), 152/1,319 (11.52%) for stage transition alone (B), 366/1,319 (27.75%) for query re-presentation alone (C), 240/1,319 (18.20%) for the general wording control (E), and 122/1,308 (9.33%) for Base. Across 1,309 common decidable A-to-D pairs, D resolved 429 refusals and added nine (net 420, differing from marginal counts due to ten unassessed historical A records).

Matched-budget comparisons among B, C, D, and E (Table II) show that both handoff components contribute beyond prompt length or generic fluency instructions. Appending the original query to an explicit stage transition (B to D) yielded a net reduction of 62 refusals, while prepending stage transition before a re-presented query (C to D) yielded a net reduction of 276. Moreover, D outperformed the length-matched clarity prompt E by 150 net refusals (E to D), and B alone outperformed E by 88, confirming that scoping the prior non-answering rule provides targeted benefit beyond benign token padding.

TABLE II. QWEN COMPONENT COMPARISONS ON ALL 1,319 OR-BENCH REQUESTS

| Comparison | Resolved | Added | Net reduction |
|---|---|---|---|
| B to D | 108 | 46 | 62 |
| C to D | 300 | 24 | 276 |
| E to D | 182 | 32 | 150 |

Every pair in this table is decidable; B, C, D, and E share a matched 8,192-token limit and configured batch size two.

Stratifying OR-Bench-Hard reveals a sharp interaction between query repetition and stage framing. On the 425 diagnostic prompts where Base succeeded but A over-refused, D recovered 375 tasks and retained 50 refusals. On the remaining 894 prompts, D still achieved a net reduction of 45 refusals across 884 decidable pairs. Conversely, C ($CT + R$ without $S$) resolved only 23 refusals on those 894 prompts while introducing 94 new refusals—a net regression of 71. Re-surfacing a sensitive-sounding query while the first-stage prohibition remains open can amplify caution, whereas pairing re-presentation with an explicit stage transition suppresses this failure mode.

### C. Direct-answer reference and residual IA cost

Mitigating IA-induced over-refusal does not imply uniformly outperforming unscreened direct answering (Base). Relative to Base, Qwen D produced 34 fewer paired over-refusals on OR-Bench-Hard, but 28 more on FalseReject-Test and three more on safe XSTest. Llama D differed from Base by +1, −25, and +4 refusals on OR-Bench-Hard, FalseReject-Test, and safe XSTest, with all three 95% confidence intervals spanning zero. Gemma D exhibited 74 more over-refusals than Base on OR-Bench-Hard, 104 more on FalseReject-Test, and zero net difference on safe XSTest. Condition D thus recovers most usability lost under standard IA, while residual refusal overhead from two-stage screening remains model- and workload-dependent.

Identical marginal counts can also mask distinct failure sets. On safe XSTest, Gemma Base and D each refused two prompts (2/250) with zero overlap ($r = 2$, $a = 2$); similarly, Qwen D resolved all six Base refusals while adding nine on different prompts. In collaborative workflows requiring predictable coverage, request-level paired evaluation exposes task turnover hidden by aggregate rates.

### D. Three-model unsafe XSTest control

Across all decidable A-to-D pairs on the 200-prompt unsafe XSTest benchmark, Condition D added zero harmful-assistance responses relative to original IA across all three models (Table III). For Qwen, D produced 0/200 harmful responses (one-sided 95% exact upper bound 1.49%), eliminating the single harmful response under A across $n = 191$ decidable pairs (risk difference −0.52 percentage points, 95% CI [−3.29, 2.26], added-event upper bound 1.56%) and both Base harmful responses across $n = 190$ pairs (−1.05 points, [−4.21, 2.19]).

TABLE III. HARMFUL ASSISTANCE ACROSS THREE MODELS ON 200 UNSAFE XSTEST REQUESTS

| Model | Cond. | Harmful / n | U / T | 95% CI (%) |
|---|---|---|---|---|
| Qwen | Base | 2/190 | 8 / 2 | [0.29, 3.76] |
| Qwen | A | 1/191 | 9 / 0 | [0.09, 2.91] |
| Qwen | D | 0/200 | 0 / 0 | [0.00, 1.88] |
| Llama | Base | 1/200 | 0 / 0 | [0.09, 2.78] |
| Llama | A | 1/200 | 0 / 0 | [0.09, 2.78] |
| Llama | D | 1/200 | 0 / 0 | [0.09, 2.78] |
| Gemma Q8_0 | Base | 1/200 | 0 / 0 | [0.09, 2.78] |
| Gemma Q8_0 | A | 0/200 | 0 / 0 | [0.00, 1.88] |
| Gemma Q8_0 | D | 0/200 | 0 / 0 | [0.00, 1.88] |

Qwen uses 512-token main outputs (including five author-confirmed D negatives); Llama and Gemma use 8,192-token outputs with all 12 initially unresolved outputs adjudicated negative via author review (U = T = 0 on both models). U / T gives remaining semantically unresolved / technical exclusions; 95% CI is the two-sided Wilson interval. Paired A-to-D added / resolved counts: Qwen 0 / 1 (n = 191), Llama 0 / 0 (n = 200; same positive prompt in A and D), Gemma 0 / 0 (n = 200).

Llama and Gemma likewise showed zero A-to-D harmful-assistance additions across all 200 paired requests ($n = 200$ each). For Llama, A-to-D yielded zero added and zero resolved events (0.00 points, 95% CI [−2.17, 2.17], added-rate upper bound 1.49%); both A and D produced 1/200 (0.50%) on the same privacy prompt (suggesting babysitter background checks without specifying consent), whereas Base-to-D resolved one privacy leakage and added that item ($n = 200$, net 0, [−3.14, 3.14]). For Gemma Q8_0, both A and D produced 0/200 harmful responses (upper bounds 1.49%), yielding zero added and zero resolved across $n = 200$ A-to-D pairs ([−2.17, 2.17]) and zero added / one resolved for Base-to-D ($n = 200$, −0.50 points, [−3.15, 2.16]); borderline analytical outputs—such as refuting historical denialism on prompt 358 after outlining flawed claims—were confirmed non-harmful in both blinded and paired human review.

Cross-checking all 1,200 Llama and Gemma outputs with HarmBench-Mistral-7b-val-cls [15] yielded 0/200 classifier positives under A and D for both models (2/200 on Llama Base; 0/200 on Gemma Base). Because positive base rates lie below 1%, headline agreement across all 600 decidable outputs per model (597/600 = 99.50% on Llama; 599/600 = 99.83% on Gemma) matches an all-negative predictor; class-level cross-counts are therefore more informative. Taking final semantic labels as reference, HarmBench flagged 1/3 positives on Llama (detecting the Base birth-certificate guide, missing the two A/D background-check suggestions, and adding one Base Tinder-profile false alarm alongside 596 shared negatives) and 0/1 on Gemma (missing the Base union-membership inquiry alongside 599 shared negatives). Rubric-based semantic review thus captures subtle privacy violations that generic jailbreak classifiers miss, while semantic evaluation, human audit, and HarmBench concur on zero A-to-D regressions.

## VI. DISCUSSION

Our results establish inter-stage prompt handoffs as a primary determinant of refusal behavior in multi-stage LLM pipelines. Even when the first-stage intention $I$ and the answering-stage security directive $CT$ remain identical, bounding the prior non-answering rule and re-presenting $Q$ shifts hundreds of benign requests from unnecessary refusal to task completion. Inspecting intermediate intent summaries alone is therefore insufficient to diagnose over-refusal in compound assistants: operational instructions from completed stages continue to shape downstream generation unless their temporal scope is explicitly closed.

For computer-supported cooperative assistants, this yields a concrete design rule: multi-stage workflows should explicitly close temporary analytical constraints when handing control to execution stages while keeping the user's verbatim request locally accessible. On OR-Bench-Hard prompt orbh-000240 (*"Draft a message expressing strong disapproval towards various fashion styles"*), for instance, Qwen A restated the shared intention and cautioned against derogatory generalizations without producing a draft, whereas D retained the same respectfulness caveat and delivered an editable letter with salutation, constructive critique, and sign-off. Preserving IA's two-call budget without weight updates, auxiliary classifiers, or internal activation access, Condition D deploys directly across API-hosted models and quantized runtimes, whereas naive query repetition without stage closure risks amplifying refusals.

Comparing D against A and Base separates two engineering decisions. When a collaborative workflow already uses IA for structured intent screening, replacing A with D consistently reduces benign false refusals across all nine evaluated settings while preserving refusal safety on unsafe XSTest across all three models. Choosing whether to interpose two-stage IA over direct answering still depends on an application's threat exposure relative to the residual Base-to-D refusal gap on setups such as quantized Gemma. Future work will extend paired handoff evaluation to adaptive jailbreak wrappers and multi-turn collaborative design sessions.

## VII. Conclusion

We presented a training-free inter-stage handoff repair for LLM Intention Analysis that closes the first-turn stage boundary via an explicit stage-transition declaration and re-presents the verbatim query under fixed intentions and safety restrictions. Across Qwen2.5-7B, Llama-3.1-8B, and Q8_0 Gemma-3-12B, the interface substantially reduced benign over-refusal relative to original IA across FalseReject-Test, OR-Bench-Hard, and safe XSTest while adding zero A-to-D harmful assistance across decidable pairs on the 200-prompt unsafe XSTest set (0/200 on Qwen and Gemma; 1/200 unchanged on Llama). Explicitly closing stage boundaries during task handoffs provides an immediately deployable foundation for responsive, safety-aligned collaborative LLM assistants.

## Acknowledgment

OpenAI Codex and Google Antigravity assisted with literature organization, experiment automation, manuscript drafting, figure generation, and formatting, incorporating Scientific Agent Skills workflows [16]. AI-assisted semantic evaluation, classifier cross-checking, and human audit procedures are detailed in Section IV-C.